\documentclass{article}
\usepackage{graphicx} 
\usepackage{amsmath}
\usepackage{booktabs}
\usepackage{placeins}
\usepackage[margin=4cm]{geometry}
\usepackage[font=small,labelfont=bf]{caption}

\usepackage{float}
\usepackage{tikz}
\newcommand{\sd}[1]{\,{\scriptstyle\pm\,#1}}
\definecolor{oiOrange}{HTML}{E69F00}
\definecolor{oiSky}{HTML}{56B4E9}
\definecolor{oiGreen}{HTML}{009E73}
\definecolor{oiYellow}{HTML}{F0E442}
\definecolor{oiPink}{HTML}{CC79A7}

\usepackage{xurl}
\usepackage[hidelinks]{hyperref}
\usepackage{needspace}
\newcommand{\crit}[1]{\par\smallskip{\centering\textit{#1}\par}\smallskip\noindent}

\title{Inferring Coupling and Screening Parameters of Two-Dimensional Yukawa Liquids from Single Snapshots using Convolutional Neural Networks and Radial Distribution Functions}
\author{
    Kushman Goyal\textsuperscript{1,*},
    Vishnu S. Chinta\textsuperscript{1}, \\
    Siddhartha S. Kausik\textsuperscript{2},
    Rakesh Moulick\textsuperscript{2, 3}\\[6pt]
    \small \textsuperscript{1}International Institute of Information Technology Bangalore,\\
    \small \phantom{\textsuperscript{1}}Bengaluru 560100, Karnataka, India\\
    \small \textsuperscript{2}Centre of Plasma Physics – Institute for Plasma Research, Guwahati 782402, Assam, India\\
    \small \textsuperscript{3}Homi Bhabha National Institute, Training School Complex, Anushaktinagar, Mumbai, 400094, India\\
    \small \textsuperscript{*}Corresponding author, \href{mailto:kushman.goyal@iiitb.ac.in}{kushman.goyal@iiitb.ac.in}\\
    \small ORCID \href{https://orcid.org/0009-0007-8709-8555}{0009-0007-8709-8555}
}

\date{}

\begin{document}
\maketitle

\begin{abstract}
We infer the coupling parameter $\Gamma$ and screening parameter $\kappa$ of
a two-dimensional (2D) Yukawa liquid from single static snapshots with
convolutional neural networks (CNNs), and compare them with methods based on
the pair correlation function $g(r)$. Training data come from our own
molecular dynamics code, with $256$ particles in a periodic square box
integrated with velocity Verlet under a Langevin thermostat. The dataset
covers $20$ values of $\Gamma \in [2, 1200]$ and $10$ values of
$\kappa \in [1, 3]$, with $10$ independent runs each. After an
equilibration test, $1380$ liquid snapshots of $138$ state points remain,
divided by a five-fold split over state points. Each snapshot is rasterized
into an image whose blur is tuned for the network. The CNN has three
convolutional blocks with circular padding and global average pooling, with
hyperparameters chosen by Optuna. It is compared with five $g(r)$ estimators
on accuracy, separation of $\Gamma$ from $\kappa$, information on $\kappa$
beyond the effective coupling $\Gamma^*$, and speed. The effective coupling
is fully contained in $g(r)$ ($R^2 = 0.966$), where the CNN does slightly
worse because it reaches $\Gamma^*$ only through $\Gamma$ and $\kappa$.
For $\kappa$ the CNN is significantly better ($R^2 = 0.49$ against $0.37$),
removes $44\%$ of the error left by an exact $\Gamma^*$ against $30\%$ for
$g(r)$, and is the only method that partly separates $\Gamma$ from $\kappa$.
All methods need only milliseconds per snapshot on a laptop CPU. A single
snapshot thus holds screening information beyond pair correlations.
\end{abstract}

\section{Introduction}
 Machine learning is increasingly used to study dusty plasmas and the Yukawa liquids and crystals they form. Convolutional neural networks (CNNs) trained on images of two-dimensional (2D) complex plasmas can distinguish crystals from liquids, locate the melting line, and identify the hexatic phase \cite{huang2022}\cite{li2024}\cite{du2024}. Other models learn from particle trajectories instead of images. They have recovered the forces acting on the grains, including non-reciprocal ones that standard theory did not predict \cite{yu2022}\cite{yu2025}, and the screening and coupling of the whole system from the motion of a single grain \cite{liang2023}\cite{liang2025}.

The appeal is easy to see. A dusty plasma experiment records thousands of
frames, each holding the position of every grain. Traditional estimators 
first reduce a frame to a few numbers chosen by hand, 
such as a peak height or a diffusion coefficient. A CNN takes the whole configuration
and learns its features, such as the local hexagonal order or the
arrangement of defects. We test whether such features explain any gain in
Sec.~\ref{sec:discussion}. Once trained, it also returns an answer in
milliseconds (we compare speeds in Sec.~\ref{sec:results}). Whether this extra information exists and whether a network
can find it in a single frame is not obvious. Any advantage has to be shown against
the classical methods on the same data to verify the feasibility of using CNNs.

The grains in a dusty plasma are micrometer-sized solids that charge up
to thousands of electrons, and the surrounding plasma screens their mutual force of
repulsion~\cite{merlino2004}\cite{fortov2005}\cite{morfill2009}. In laboratory
discharges they can be levitated in a single layer and imaged one by
one~\cite{thomas1994,chu1994}. Their interaction is well described by a
Yukawa potential (screened Coulomb)~\cite{konopka2000}, so a 2D layer in
equilibrium is fixed by two dimensionless numbers. The coupling parameter,
which compares the Coulomb energy of neighboring grains with their thermal
energy~\cite{ichimaru1982}, is

\begin{equation}
    \Gamma = \frac{Q^2}{4\pi\varepsilon_0 a k_B T},
    \label{eq:gamma}
\end{equation}

and the screening parameter, which compares their spacing with the
screening length, is

\begin{equation}
    \kappa = \frac{a}{\lambda_D}.
    \label{eq:kappa}
\end{equation}

Here $Q$ is the grain charge, $T$ the grain kinetic
temperature, $\lambda_D$ the Debye length and $a = (\pi n)^{-1/2}$ the
Wigner--Seitz radius with areal density $n$. At small $\Gamma$ the layer is a liquid and above a melting coupling parameter $\Gamma_m(\kappa)$, it freezes into a hexagonal crystal~\cite{hartmann2005}. \\

The classical route to finding $\Gamma$ and $\kappa$ goes through the radial distribution function $g(r)$, the probability of finding a grain at distance $r$ from another one~\cite{hansen2013}. Ott \textit{et al.} showed that in 2D Yukawa liquids,
the height of the first peak of $g(r)$ is set almost entirely by an
effective coupling parameter $\Gamma^{*}$, a function of $\Gamma$
and $\kappa$, and used it to measure plasma parameters without disturbing
the system~\cite{ott2011}\cite{ott2014}. A similar effective coupling,
$\Gamma^{*} = \Gamma f(\kappa)$, follows from the energy scale near the
melting point~\cite{vaulina2002}. However, two liquids with the same
$\Gamma^{*}$ but different $\kappa$ have a similar $g(r)$
(Fig.~\ref{fig:kappastructure}), so it
pins down $\Gamma^{*}$ well but separates $\Gamma$ from $\kappa$ poorly.
In principle the long-wavelength limit of the static structure factor also
carries $\kappa$~\cite{krimans2026}, but small wave numbers are poorly
sampled in a single snapshot of a few hundred particles, as we confirm in
Sec.~\ref{sec:discussion}. This is exactly where a model that sees more than pair correlations could help.\\

To our knowledge, no study has asked how much of $\Gamma$ and $\kappa$ a CNN
can recover from a single static snapshot of a 2D Yukawa liquid, or compared
such a network with $g(r)$-based estimators on the same snapshots. Earlier
CNNs either classified the phase from snapshots~\cite{huang2022}\cite{li2024}\cite{du2024}
or inferred $\kappa$, and later $\Gamma$, from the motion of individual grains
over many frames~\cite{liang2023}\cite{liang2025}.\\

We answer both questions with simulated data. We generate single
snapshots of equilibrated 2D Yukawa liquids with a validated molecular
dynamics code, and train two CNNs on them, one that predicts $\Gamma$ and
$\kappa$ together and one that predicts $\Gamma$ alone. We compare both with
methods built on the $g(r)$ of the same snapshots, using identical
five-fold cross-validation splits, hyperparameters chosen using Optuna on validation data only, and the same accuracy and timing measurements for every method. \\

We find that $g(r)$ already contains the effective coupling $\Gamma^*$, and
a CNN does no better there, but that a single snapshot holds additional
information on the screening parameter $\kappa$, which the CNN partly
recovers and $g(r)$, even with added structural descriptors, does not. \\

Section~\ref{sec:sim} describes the simulations, Sec.~\ref{sec:dataset}
the dataset, Sec.~\ref{sec:methods} the CNNs, Sec.~\ref{sec:traditional}
the $g(r)$ methods, and Sec.~\ref{sec:evaluation} how they are compared.
Section~\ref{sec:results} gives the results, Sec.~\ref{sec:discussion}
discusses what they say about the information held in a single snapshot, and Sec.~\ref{sec:conclusion} concludes with the limits of this study and the next steps.

\section{Simulation Method}
\label{sec:sim}
All data in this work are generated with a molecular dynamics (MD) code that we
wrote in Python. We simulate $N = 256$ identical point-like particles in a square
box of side $L = \sqrt{\pi N}$ with periodic boundaries. Each pair of particles
interacts through the Yukawa potential
\begin{equation}
    \phi(r) = \frac{Q^2}{4\pi\varepsilon_0}\,\frac{e^{-r/\lambda_D}}{r},
    \label{eq:yukawa}
\end{equation}
summed over all pairs with the minimum-image convention. We work in reduced
units: lengths in units of the Wigner--Seitz radius $a = (\pi n)^{-1/2}$,
energies in units of $Q^2/(4\pi\varepsilon_0 a)$ and masses in units of the
particle mass $m$, with $k_B = 1$,
\begin{equation}
    a = 1, \qquad m = 1, \qquad \frac{Q^2}{4\pi\varepsilon_0 a} = 1, \qquad k_B = 1.
    \label{eq:units}
\end{equation}
Time is measured in units of $t_0 = (4\pi\varepsilon_0 m a^3/Q^2)^{1/2}$,
which equals $1$ in these units. The box side $L = \sqrt{\pi N}$ gives a density $n = N/L^2 = 1/\pi$, so the
area per particle is $\pi a^2$ and $a = 1$ exactly. In these units the pair
potential and the magnitude of the force between two particles a distance $r$
apart are
\begin{equation}
    U(r) = \frac{e^{-\kappa r}}{r}, \qquad
    F(r) = -\frac{dU}{dr} = (1 + \kappa r)\,\frac{e^{-\kappa r}}{r^2},
    \label{eq:potential}
\end{equation}
and the coupling parameter of Eq.~\eqref{eq:gamma} reduces to
\begin{equation}
    T = \frac{1}{\Gamma}.
    \label{eq:temperature}
\end{equation}

\begin{figure}[htbp]
\centering
\includegraphics[width=\linewidth]{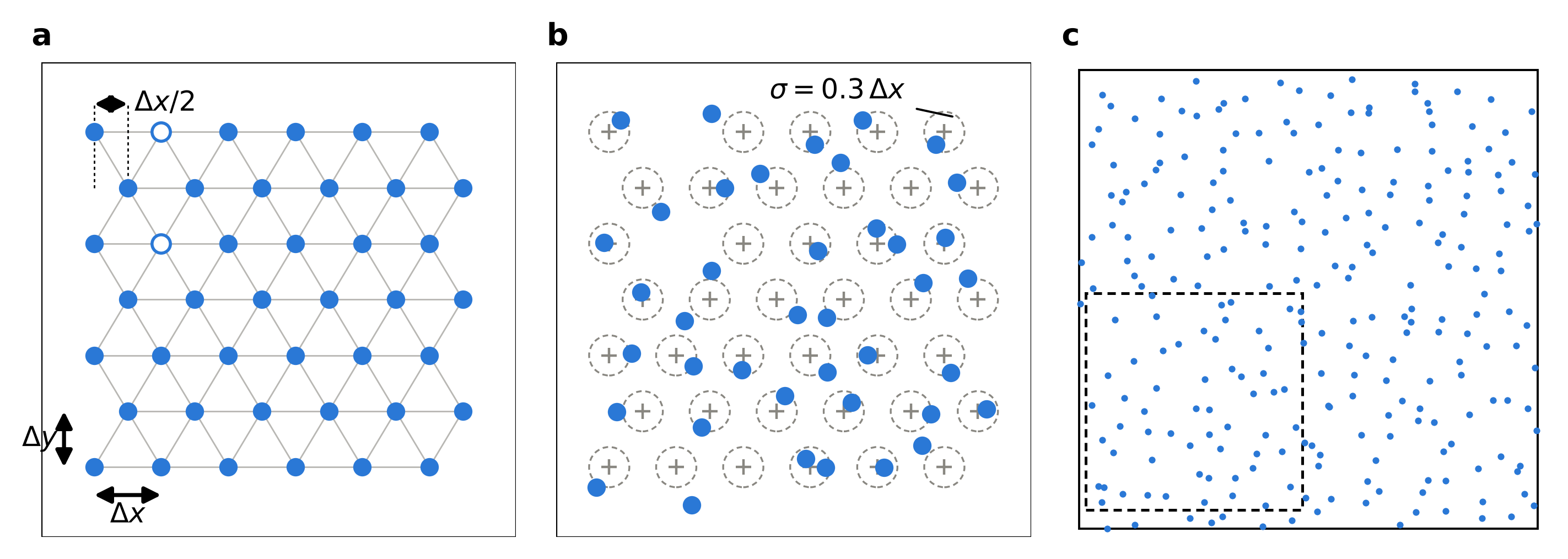}
\caption{Initial configuration of a run. (a)~A triangular lattice with
open circles marking sites dropped at random to leave $N = 256$ particles.
(b)~The same patch after each particle is displaced from its site ($+$) by a
Gaussian random step of standard deviation $0.3\,\Delta x$ (dashed circles).
(c)~The full box at $t = 0$.}
\label{fig:lattice}
\end{figure}

Every run starts from a slightly disturbed triangular lattice
(Fig.~\ref{fig:lattice}). With $n_r = \lceil\sqrt{2N/\sqrt{3}}\,\rceil$ rows
and $n_c = \lceil N/n_r\rceil$ columns, each lattice point is moved by
$0.3\,R\,\Delta x$ in $x$ and in $y$, where $\Delta x = L/n_c$ is the column
spacing and $R$ is drawn independently from a standard normal distribution.
The $n_r n_c - N$ extra sites are removed at random. \\

Initial velocities are drawn from the Maxwell--Boltzmann distribution at the
target temperature. In reduced units ($m = k_B = 1$) each velocity component is
an independent Gaussian random number with zero mean and variance $T$,
\begin{equation}
    v_{i,\alpha} = \sqrt{T}\,R_{i,\alpha}, \qquad \alpha \in \{x, y\},
    \label{eq:vel}
\end{equation}
where $R_{i,\alpha}$ is drawn from a standard normal distribution. The mean
velocity is then subtracted from every particle, so that the total momentum is
zero and the system does not drift as a whole. Finally, all velocities are
rescaled by a common factor so that the instantaneous kinetic temperature,
\begin{equation}
    T_{\mathrm{kin}} = \frac{1}{2N}\sum_{i=1}^{N} |\mathbf{v}_i|^2,
    \label{eq:tkin}
\end{equation}
which follows from equipartition with two degrees of freedom per particle,
equals the target $T = 1/\Gamma$ exactly. Positions and velocities are drawn
from the same random number generator, seeded with the sample number, so each
run can be reproduced exactly. \\

After the initialization, the equations of motion are integrated in steps of $\Delta t = 0.01\,t_0$. Each step is a Velocity Verlet update \cite{verlet1967}\cite{swope1982}, which moves the particles under their mutual forces, combined with a Langevin thermostat that holds the temperature at its target \cite{bussi2007}. The thermostat is applied for half a step before and half a step
after the Velocity Verlet update (the O--BAB--O splitting of
Ref.~\cite{bussi2007}), with friction rate $\gamma = 1/t_0$. In reduced units ($m = 1$), one full step from $t$ to $t + \Delta t$ reads
\begin{align}
    \mathbf{v}_i &\leftarrow c_1\,\mathbf{v}_i + c_2\,\boldsymbol{\eta}_i,
        \label{eq:O1}\\
    \mathbf{v}_i &\leftarrow \mathbf{v}_i + \tfrac{1}{2}\,\Delta t\,\mathbf{F}_i,
        \label{eq:B1}\\
    \mathbf{x}_i &\leftarrow \left(\mathbf{x}_i + \Delta t\,\mathbf{v}_i\right) \bmod L,
        \label{eq:A}\\
    \mathbf{v}_i &\leftarrow \mathbf{v}_i + \tfrac{1}{2}\,\Delta t\,\mathbf{F}_i,
        \label{eq:B2}\\
    \mathbf{v}_i &\leftarrow c_1\,\mathbf{v}_i + c_2\,\boldsymbol{\eta}'_i,
        \label{eq:O2}
\end{align}
where the force in Eq.~\eqref{eq:B2} is recomputed at the new positions,
\begin{equation}
    \mathbf{F}_i = \sum_{j \neq i} \left(1 + \kappa r_{ij}\right)
    \frac{e^{-\kappa r_{ij}}}{r_{ij}^{3}}\,\mathbf{r}_{ij},
    \qquad \mathbf{r}_{ij} = \mathbf{x}_i - \mathbf{x}_j,
    \label{eq:force_sum}
\end{equation}
with $\mathbf{r}_{ij}$ taken under the minimum-image convention and
$r_{ij} = |\mathbf{r}_{ij}|$, and the thermostat coefficients are
\begin{equation}
    c_1 = e^{-\gamma\Delta t/2}, \qquad c_2 = \sqrt{T\left(1 - c_1^{2}\right)},
    \label{eq:c1c2}
\end{equation}
with $\boldsymbol{\eta}_i$ and $\boldsymbol{\eta}'_i$ independent vectors of
standard normal random numbers, drawn afresh at every step. \\

To measure how crystalline a snapshot is, we use the bond-orientational order
parameter of the theory of two-dimensional
melting~\cite{halperin1978}\cite{nelson1979}. For each particle $j$, we find its six
nearest neighbours $k = 1,\dots,6$ (minimum image) and the angle
$\theta_{jk}$ that the bond from $j$ to $k$ makes with the $x$ axis. The local
order of particle $j$ is
\begin{equation}
    \psi_6^{(j)} = \frac{1}{6}\sum_{k=1}^{6} e^{\,6 i \theta_{jk}},
    \label{eq:psi6_local}
\end{equation}
and the order of the whole snapshot is the mean of its magnitude,
\begin{equation}
    \psi_6 = \frac{1}{N}\sum_{j=1}^{N} \left|\psi_6^{(j)}\right|.
    \label{eq:psi6}
\end{equation}

In a perfect triangular lattice the six bonds are $60^\circ$ apart, so the
angles $6\theta_{jk}$ differ by multiples of $360^\circ$; all six terms in
Eq.~\eqref{eq:psi6_local} then point the same way and $\psi_6 = 1$. In a
disordered system the bond angles are random, the terms partly cancel, and
$\psi_6$ is small. For our box, $\psi_6 = 1.0$ for a perfect lattice and
$\psi_6 \approx 0.37$ for particles placed uniformly at random. \\

\begin{figure}[htbp]
\centering
\includegraphics[width=\linewidth]{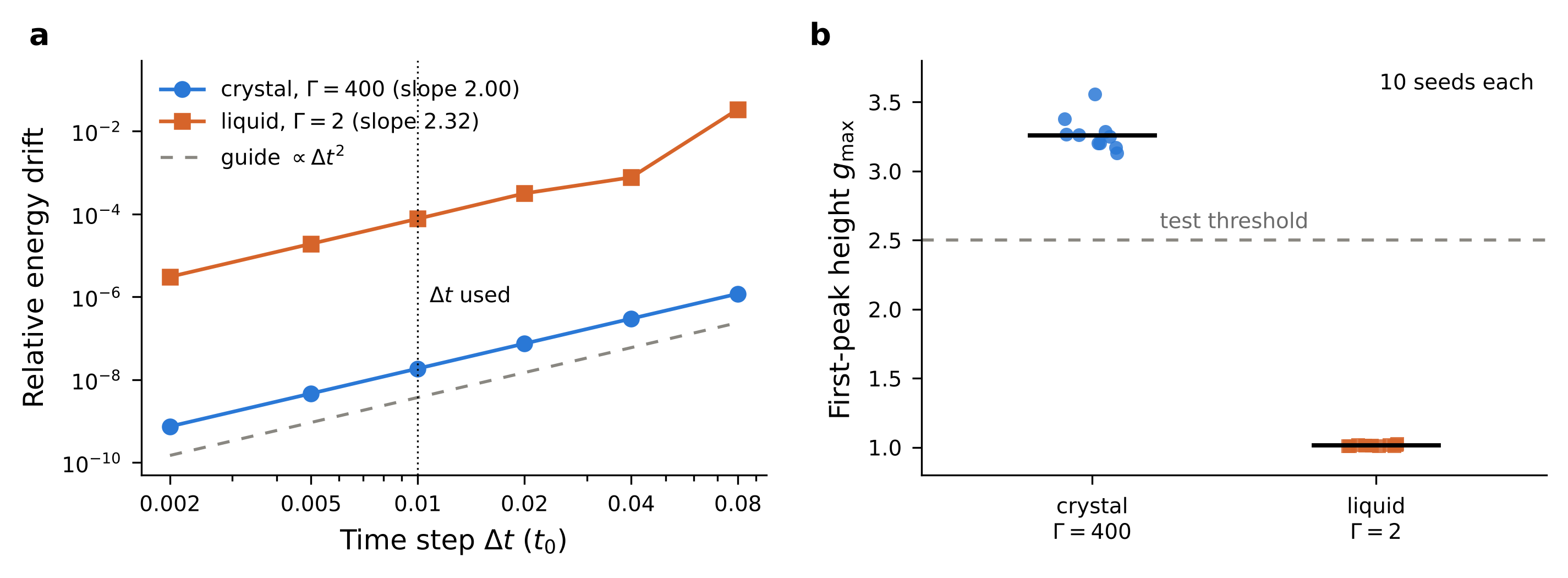}
\caption{Validation of the simulation code ($N = 256$, $\kappa = 1$).
(a)~Relative drift of the total energy in runs of $20\,t_0$ without the
thermostat, against the time step, for a crystal ($\Gamma = 400$) and a
liquid ($\Gamma = 2$); the dashed line is a guide proportional to
$\Delta t^{2}$ and the dotted line marks the time step used. (b)~Height of
the first peak of $g(r)$ for $10$ independent runs of each; bars mark the
medians and the dashed line the crystal threshold $g_{\max} = 2.5$ of test~5.}
\label{fig:validation}
\end{figure}

Before generating data, the code must pass five tests, run at a crystalline
($\Gamma = 400$) and a liquid ($\Gamma = 2$) state point with $\kappa = 1$.
\begin{enumerate}
    \item \emph{Momentum conservation.} The net force should vanish to machine
          precision, $|\sum_i \mathbf{F}_i| < 10^{-10}$.
    \item \emph{Energy conservation.} Without the thermostat, the relative
          total energy drift over $20\,t_0$ should stay below $10^{-2}$. 
    \item \emph{Thermostat.} With the thermostat, the mean kinetic temperature
          after the first $2000$ steps should lie within $5\%$ of its target.
    \item \emph{Normalization of $g(r)$.} For uniformly random positions, the
          computed $g(r)$ should average to $1$ within $5\%$.
    \item \emph{Structure.} The first peak of $g(r)$ should separate the two phases,
          with $g_{\max} > 2.5$ for the crystal. Over $10$ independent runs, $g_{\max}$ lies between $3.13$ and
          $3.56$ for the crystal and between $1.01$ and $1.02$ for the liquid
          (Fig.~\ref{fig:validation}b).
\end{enumerate}

The thresholds of these tests were not chosen by hand. Each was set from a
calibration sweep (time step, equilibration time, autocorrelation time,
number of bins, seed-to-seed noise with block averaging~\cite{flyvbjerg1989},
and friction rate), included with the code. For the liquid, changing the
friction rate from $0.1$ to $5\,t_0^{-1}$ moved the mean temperature by at
most $1\%$ and $g_{\max}$ by $0.3\%$, so the thermostat does not change the
equilibrium structure.

\section{Dataset}
\label{sec:dataset}

We simulate $20$ values of $\Gamma \in [2, 1200]$ and $10$ values of
$\kappa \in [1, 3]$, with $10$ runs each (Table~\ref{tab:data}). The coupling spans almost three
decades, so its values are spaced evenly in $\log\Gamma$, matching the
$\log_{10}\Gamma$ target of the networks. The values of $\kappa$ are spaced
evenly from weak to strong screening. Each run uses $N = 256$ particles,
which keeps the cost of $2000$ runs manageable (each force evaluation
scales as $N^2$) while the box is still about $15$ neighbour spacings
across. The $10$ runs of a state point use different random seeds and give
independent snapshots of the same liquid.

\begin{figure}[htbp]
\centering
\includegraphics[width=\linewidth]{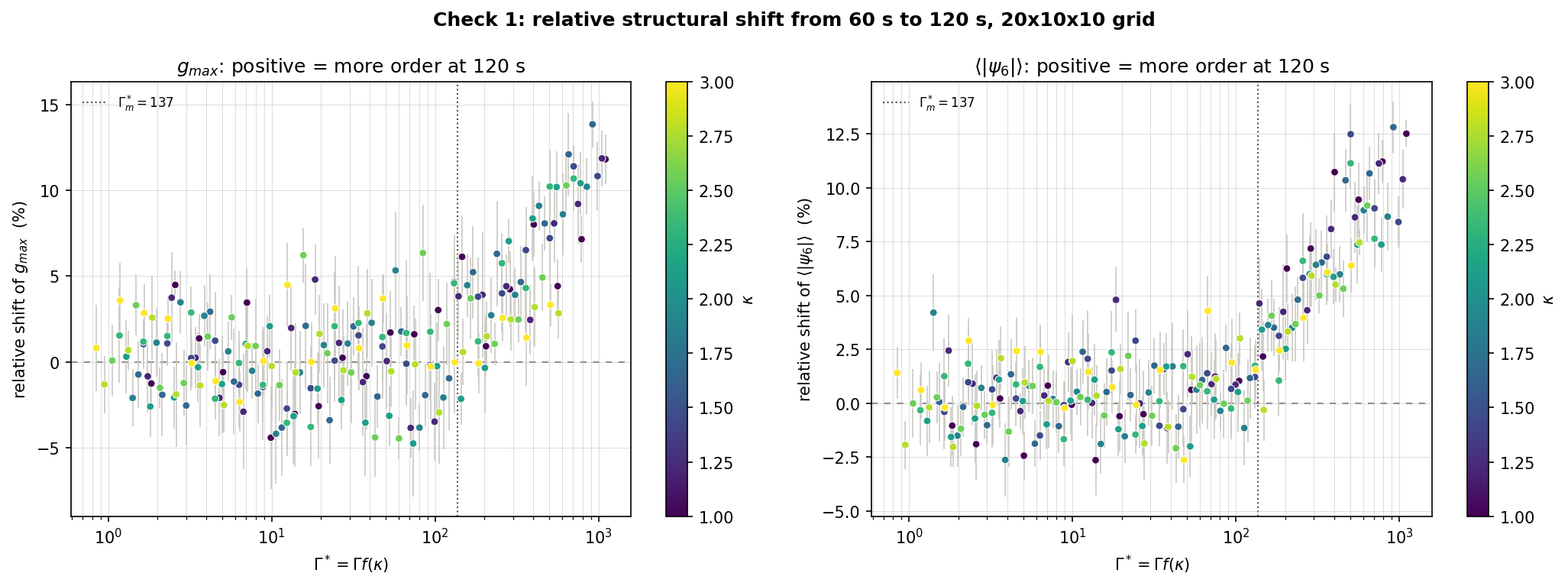}
\caption{Relative change in $g_{\max}$ (a) and $\psi_6$ (b) between
$60\,t_0$ and $120\,t_0$ against $\Gamma/\Gamma_m$. The shaded region is
kept.}
\label{fig:equil}
\end{figure}

\begin{table}[htbp]
\centering
\caption{Dataset parameters.}
\label{tab:data}
\renewcommand{\arraystretch}{1.4}
\begin{tabular}{l l}
\toprule
Parameter & Value \\
\midrule
Particles per snapshot          & $N = 256$ \\
Box side                        & $L = \sqrt{\pi N} \approx 28.4\,a$ \\
Coupling $\Gamma$               & $20$ values in $[2, 1200]$, log-spaced \\
Screening $\kappa$              & $10$ values in $[1, 3]$, evenly spaced \\
Runs per state point            & $10$, different random seeds \\
Snapshot time                   & $t = 60\,t_0$, one snapshot per run \\
Total                           & $200$ state points, $2000$ snapshots \\
Kept ($\Gamma < 0.4\,\Gamma_m$) & $138$ state points, $1380$ snapshots \\
Images for the CNNs             & $128 \times 128$ pixels, $\Delta = 0.22\,a$ \\
Split                           & $5$ folds: $3$ train, $1$ validation, $1$ test \\
\bottomrule
\end{tabular}
\end{table}
Rerunning every state point to $120\,t_0$ shows that below
$0.4\,\Gamma_m$ the median change in $g_{\max}$ and $\psi_6$ is under
$0.3\%$, while above it $\psi_6$ keeps rising (Fig.~\ref{fig:equil}; Appendix~\ref{app:equil} gives the full breakdown), where
\begin{equation}
    \Gamma_m(\kappa) = \frac{131}{1 - 0.388\kappa^2 + 0.138\kappa^3 - 0.0138\kappa^4}
    \label{eq:gm}
\end{equation}
is the melting line of 2D Yukawa systems~\cite{hartmann2005}. We therefore
keep $\Gamma < 0.4\,\Gamma_m(\kappa)$, which leaves $138$ liquid state points
and $1380$ snapshots.

\begin{figure}[htbp]
\centering
\includegraphics[width=\linewidth]{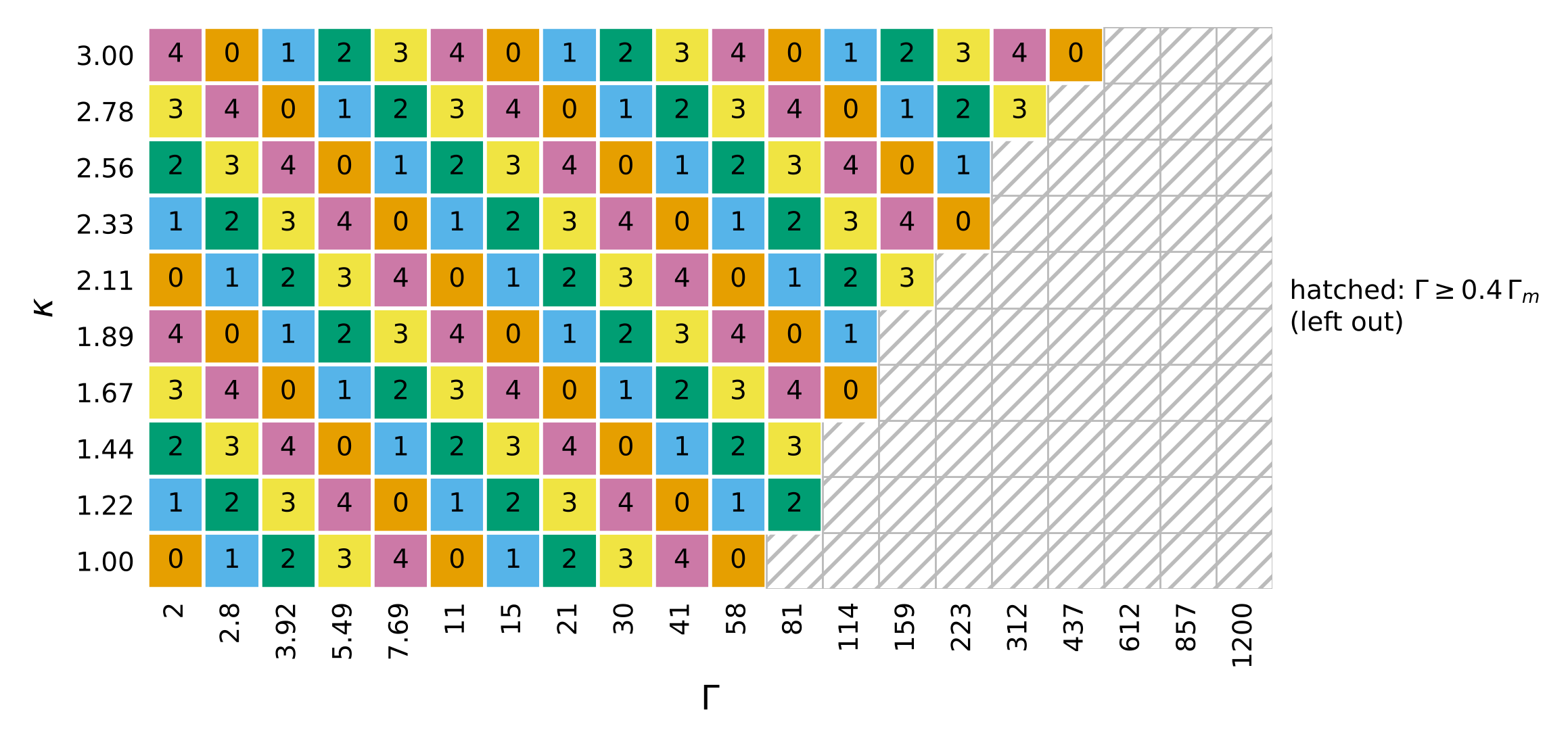}
\caption{Five-fold split of the state points. Each liquid state point is
labelled with its fold, $(i + j) \bmod 5$; hatched points lie above
$0.4\,\Gamma_m$ and are not used.}
\label{fig:folds}
\end{figure}

All methods share one five-fold split. State point $(i, j)$ goes to fold
$(i + j) \bmod 5$, so each fold spans the full $\Gamma$ range, contains
every $\kappa$, and keeps all runs of a state point together
(Fig.~\ref{fig:folds}). Each round tests on one fold, validates on the next
and trains on the other three; we report means over the five rounds. Earlier splits
and why they were rejected are listed in Appendix~\ref{app:split}.

\begin{figure}[htbp]
\centering
\includegraphics[width=\linewidth]{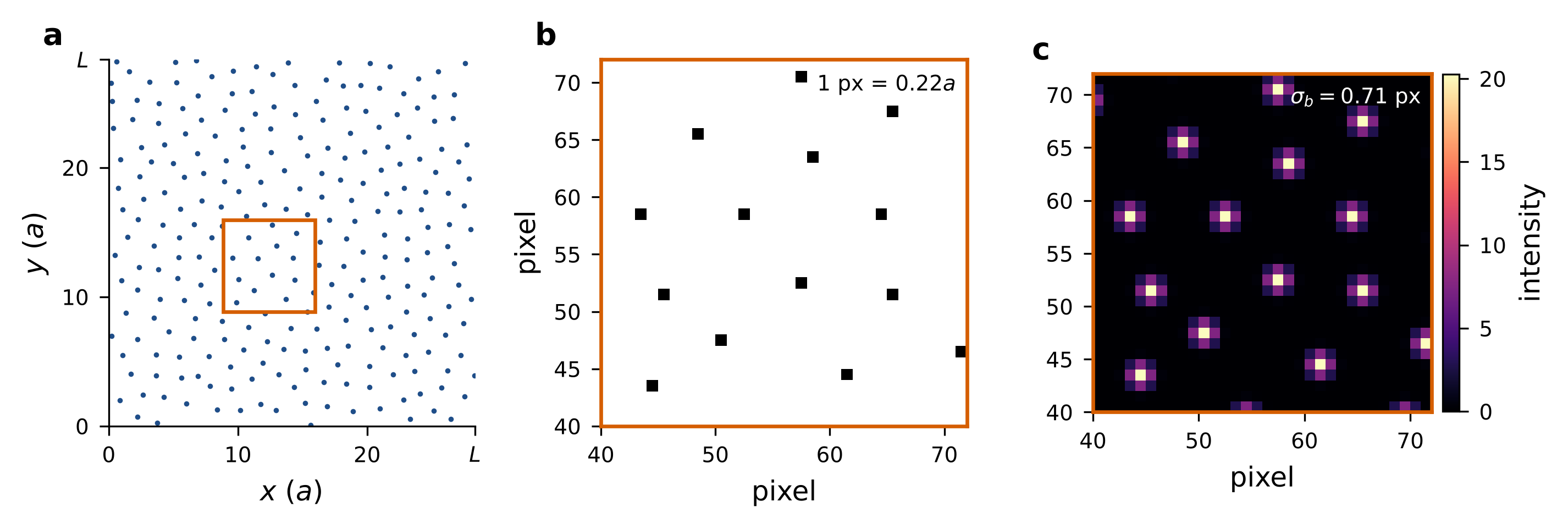}
\caption{From positions to image ($\Gamma = 58$, $\kappa = 1$).
(a)~Particle positions; the square marks the patch shown in (b) and (c).
(b)~Particle counts on the $128 \times 128$ grid. (c)~After the Gaussian
blur of Eq.~\eqref{eq:raster} with $\sigma_b = 0.71$ pixels, the input to
the joint CNN.}
\label{fig:raster}
\end{figure}

Each snapshot is stored as particle positions with its $(\Gamma, \kappa)$.
For the CNNs we convert it into an image. The box is divided into a
$128 \times 128$ grid of pixels of side $\Delta = L/128 = 0.22\,a$, and
$H_{pq}$ counts the particles in pixel $(p, q)$. The counts are smoothed with
a periodic Gaussian of width $\sigma_b$ (in pixels) and rescaled to unit
mean,
\begin{equation}
    I_{pq} = \frac{128^2\,(G_{\sigma_b} * H)_{pq}}
                  {\sum_{p'q'} (G_{\sigma_b} * H)_{p'q'}},
    \label{eq:raster}
\end{equation}
so the image does not depend on how bright it is, only on where the
particles are (Fig.~\ref{fig:raster}). Nearest neighbours are about
$1.9\,a \approx 9$ pixels apart, so the first shell is well resolved. The
blur $\sigma_b$ sets how sharp each particle looks and is tuned with the
other network settings (Sec.~\ref{sec:tuning}). The methods based on
$g(r)$ use the positions directly.

\section{Convolutional neural network}
\label{sec:methods}

\begin{figure}[htbp]
\centering
\includegraphics[width=\linewidth]{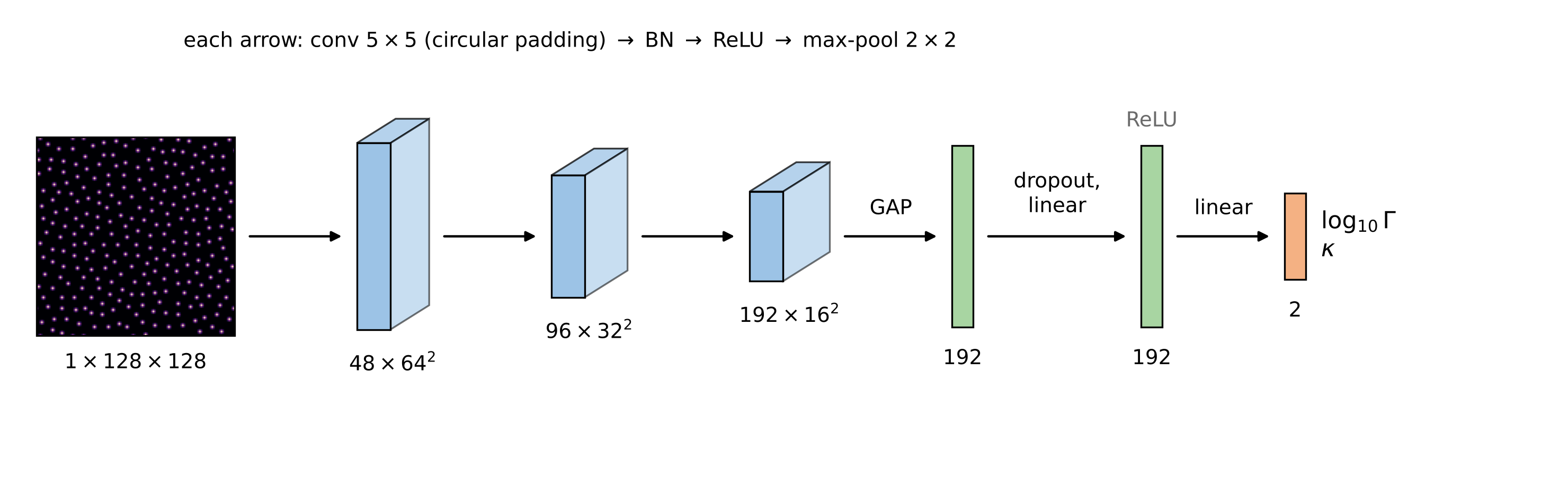}
\caption{The CNN with the tuned settings. Box height scales with image size
and box depth with the number of channels.}
\label{fig:cnn}
\end{figure}

\textit{Architecture.} The network~\cite{lecun1998} takes the
$1 \times 128 \times 128$ image of Eq.~\eqref{eq:raster} and passes it
through three identical blocks (Fig.~\ref{fig:cnn}). Each block applies
\begin{equation}
    \mathbf{x} \;\to\; \text{MaxPool}_{2\times2}\big(\text{ReLU}(\text{BN}(W * \mathbf{x}))\big),
    \label{eq:block}
\end{equation}
where $W$ is a $k \times k$ convolution, BN is batch
normalization~\cite{ioffe2015}, and pooling halves the image side. The
convolutions use circular padding, so the network sees the box as periodic,
just like the simulation. The number of channels doubles in each block
($b, 2b, 4b$). Global average pooling~\cite{lin2014} then averages each of
the $4b$ channels over the whole image, giving a vector that does not depend
on where in the box a pattern sits. After dropout~\cite{srivastava2014}, two
linear layers (width $4b$, ReLU in between) give the outputs. With the tuned
$b = 48$ and $k = 5$ the network has $615{,}650$ parameters. \\

\textit{Training.} We train a joint neural network that predicts
$y = (\log_{10}\Gamma, \kappa)$, and another one that predicts only
$\log_{10}\Gamma$. We predict $\log_{10}\Gamma$ rather than $\Gamma$, since the liquid
$\Gamma$ spans more than two decades ($2$ to $437$) and an error in
$\log_{10}\Gamma$ is a relative error, the same at every coupling. The loss we use is the smooth $L_1$ loss~\cite{girshick2015},
\begin{equation}
    \ell(\hat{y}, y) =
    \begin{cases}
        \tfrac{1}{2}(\hat{y} - y)^2, & |\hat{y} - y| < 1,\\
        |\hat{y} - y| - \tfrac{1}{2}, & \text{otherwise},
    \end{cases}
    \label{eq:loss}
\end{equation}
averaged over the outputs and the batch. We use the AdamW optimizer~\cite{loshchilov2019} with a cosine learning rate schedule~\cite{loshchilov2017} over $300$ epochs, and keep the weights with
the lowest validation loss. During training each image is rotated by a random multiple of $90^\circ$,
randomly reflected and shifted periodically. These are exact symmetries of a
periodic square box and leave $\Gamma$ and $\kappa$ unchanged, so the
network cannot rely on the orientation or position of a pattern. Everything is written in
PyTorch~\cite{paszke2019}. \\

\textit{Tuning.}
\label{sec:tuning}
Seven parameters are chosen with
Optuna~\cite{akiba2019}, using its TPE sampler~\cite{bergstra2011} and
Hyperband pruning~\cite{li2018hyperband} to stop poor trials early
(Table~\ref{tab:tuned}). Each network had $40$ trials of up to $150$
epochs, trained on the training folds of round $0$ and scored on its
validation fold; the test fold was never used. The search ranges are given
in Appendix~\ref{app:hpo}.

\begin{table}[htbp]
\centering
\caption{Tuned settings of the two networks.}
\label{tab:tuned}
\begin{tabular}{lcc}
\toprule
Setting & Joint & $\Gamma$ only \\
\midrule
Base channels $b$       & $48$                 & $48$ \\
Kernel size $k$         & $5$                  & $5$ \\
Blur $\sigma_b$ (px)    & $0.71$               & $1.04$ \\
Dropout                 & $0.09$               & $0.03$ \\
Learning rate           & $2.7\times10^{-3}$   & $1.6\times10^{-3}$ \\
Weight decay            & $2.1\times10^{-3}$   & $2.4\times10^{-4}$ \\
Batch size              & $16$                 & $16$ \\
\bottomrule
\end{tabular}
\end{table}

\section{Methods based on $g(r)$}
\label{sec:traditional}

\begin{figure}[htbp]
\centering
\begin{minipage}{0.4\linewidth}
    \centering
    \includegraphics[width=\linewidth]{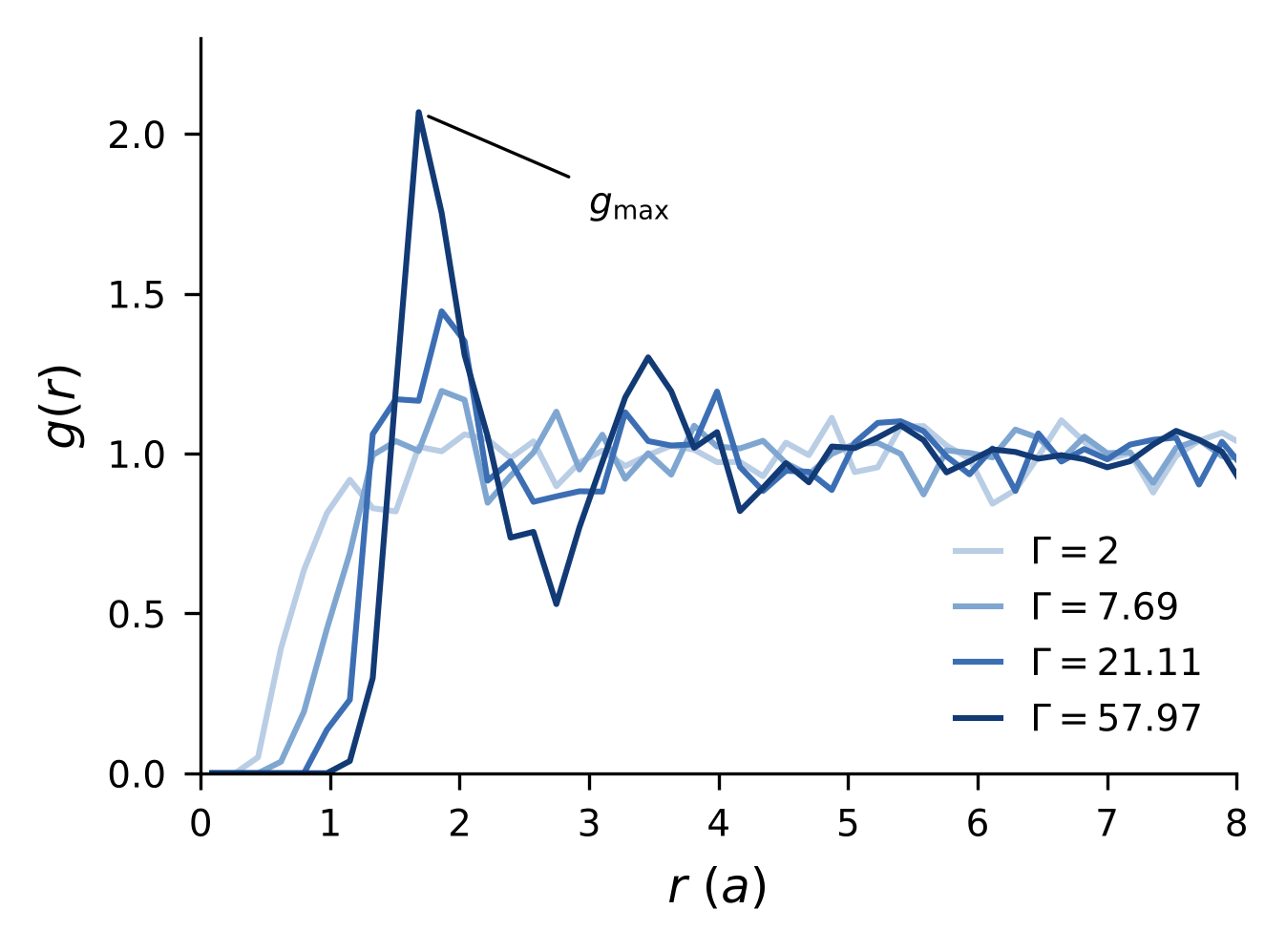}\\[-2pt]
    \small (a)
\end{minipage}\hspace{0.04\linewidth}
\begin{minipage}{0.4\linewidth}
    \centering
    \includegraphics[width=\linewidth]{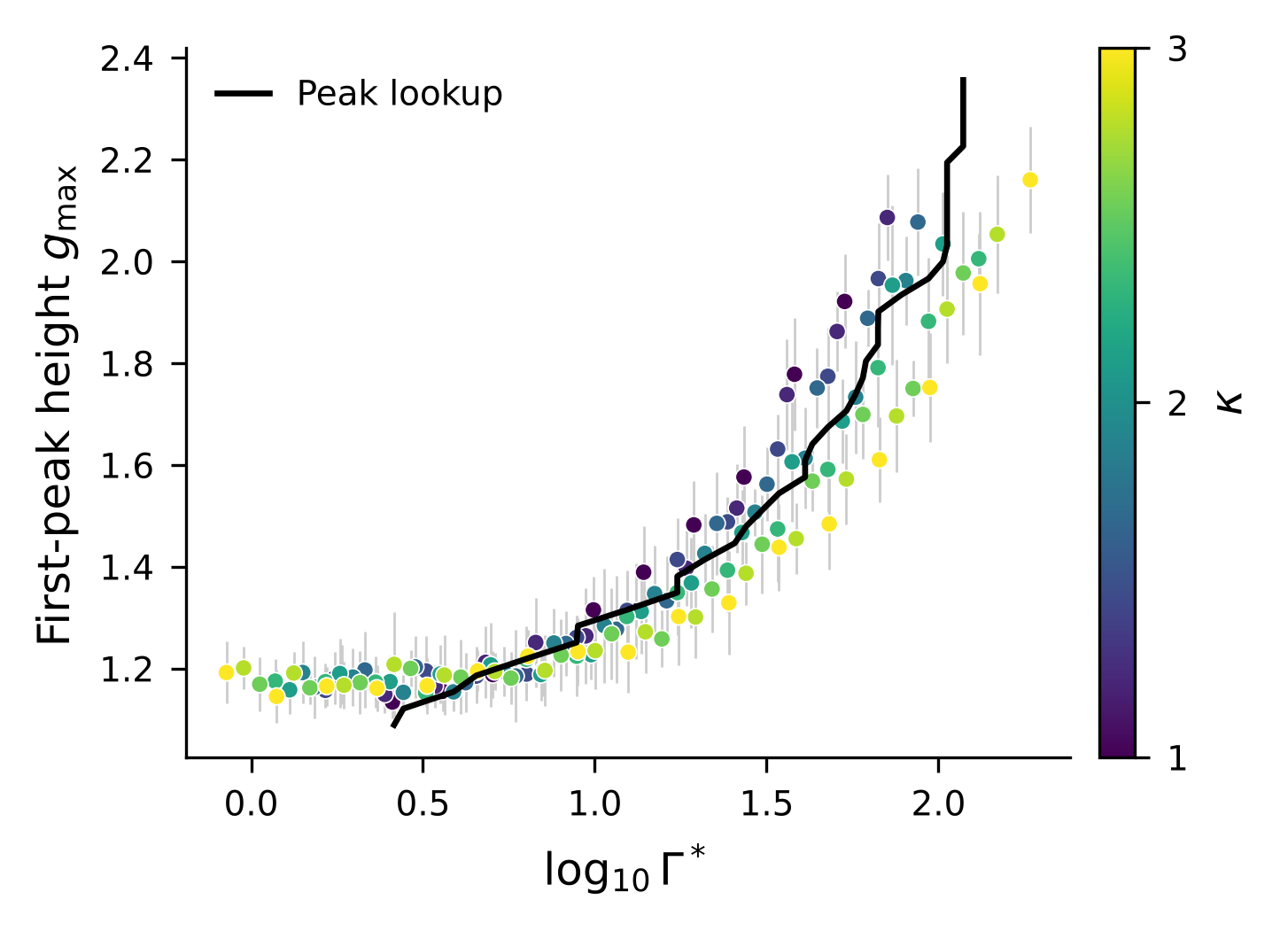}\\[-2pt]
    \small (b)
\end{minipage}\\[2pt]
\begin{minipage}{0.36\linewidth}
    \centering
    \includegraphics[width=\linewidth]{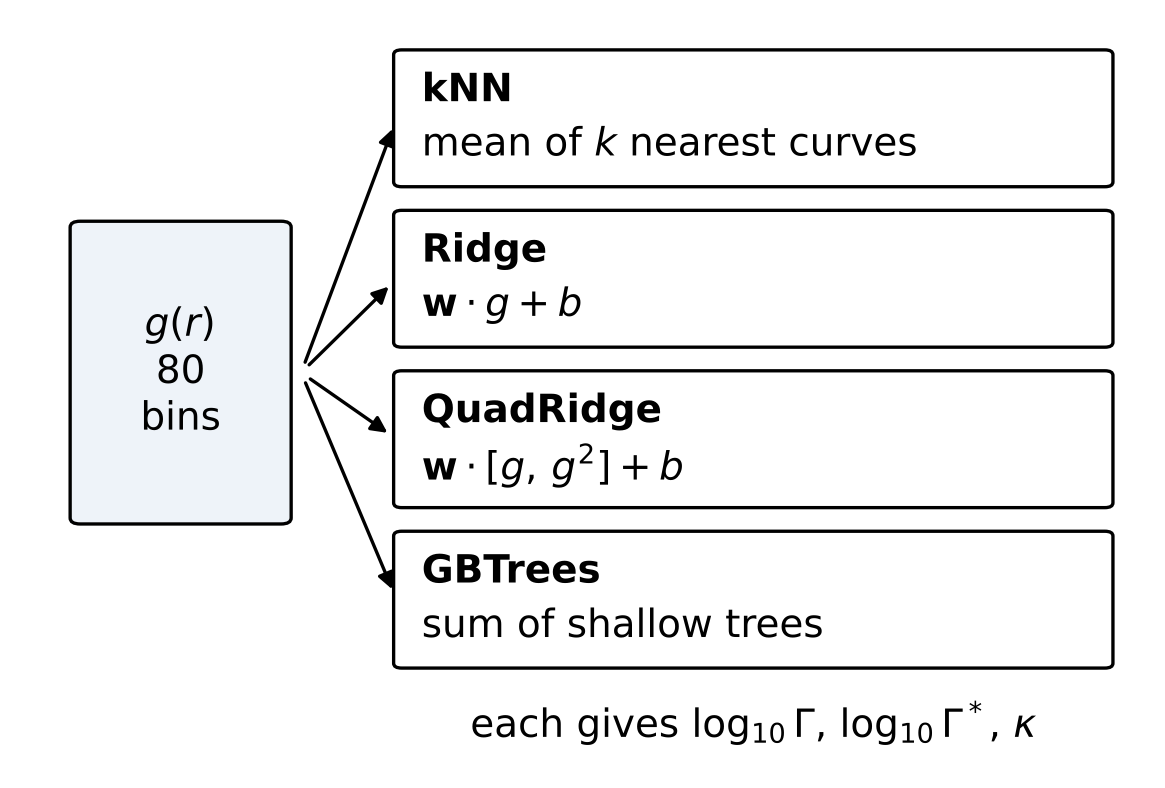}\\[-2pt]
    \small (c)
\end{minipage}
\caption{Methods based on $g(r)$. (a)~$g(r)$ of single snapshots at $\kappa = 1$; the first peak $g_{\max}$ grows with coupling. (b)~First-peak height against $\Gamma^*$ for every liquid state point (mean and standard deviation over its $10$ runs); the black curve is the lookup used by Peak. (c)~The four methods that use the whole $g(r)$.}
\label{fig:grmethods}
\end{figure}

The usual way to read coupling from structure is through the pair
correlation function~\cite{hansen2013},
\begin{equation}
    g(r) = \frac{1}{2\pi r\,\delta r\,n N}
           \sum_{i \neq j} \mathbf{1}\big[\,r \le r_{ij} < r + \delta r\,\big],
    \label{eq:gr}
\end{equation}

computed from the same snapshot with minimum-image distances $r_{ij}$, in
$80$ bins up to $L/2$ ($\delta r = 0.18\,a$), all used as features. We compare five ways of mapping these to $(\Gamma, \kappa)$, built
with NumPy and scikit-learn~\cite{pedregosa2011} (Fig.~\ref{fig:grmethods}):
\begin{itemize}
    \item \textit{Peak}: the classic route~\cite{ott2011}. The height of the
          first peak, $g_{\max}$, is mapped to $\Gamma^*$ by a monotone fit to
          the training data. It gives $\Gamma^*$ only.
    \item \textit{kNN}: the average of the $k$ training snapshots with the
          most similar $g(r)$.
    \item \textit{Ridge}: linear regression on $g(r)$ with an $L_2$
          penalty~\cite{hoerl1970}.
    \item \textit{QuadRidge}: Ridge on $[g, g^2]$, which allows a simple
          nonlinearity.
    \item \textit{GBTrees}: gradient-boosted trees~\cite{friedman2001}\cite{ke2017}.
\end{itemize}

The settings of each method ($k$, penalty strength, tree depth and learning
rate) are chosen on the validation fold of each round, exactly as for the
CNN. Two baselines set the floor: predicting the training mean, and
predicting $\kappa$ from the true $\Gamma^*$ alone, which shows how much of
$\kappa$ comes only from knowing the effective coupling.

\section{Evaluation}
\label{sec:evaluation}

We evaluate every method on four criteria, all computed on the test folds
only.

\crit{1. Accuracy} For each target ($\log_{10}\Gamma$,
$\log_{10}\Gamma^*$ and $\kappa$) we compute
\begin{equation}
    R^2 = 1 - \frac{\sum_i (\hat{y}_i - y_i)^2}{\sum_i (y_i - \bar{y})^2},
    \qquad
    \text{RMSE} = \Big[\tfrac{1}{n}\textstyle\sum_i (\hat{y}_i - y_i)^2\Big]^{1/2}
    \label{eq:metrics}
\end{equation}
on each test fold, and report the mean over the five folds $\pm$ the
standard deviation across them, which shows how much the score changes
with the choice of test fold. A method is more accurate when its
RMSE is lower and its $R^2$ closer to $1$. The CNN is more accurate than the
best $g(r)$ method if
\begin{equation}
    \Delta = \text{RMSE}_{\text{CNN}} - \text{RMSE}_{g(r)} < 0
    \label{eq:delta}
\end{equation}
holds within its $95\%$ interval~\cite{efron1993}, obtained by
resampling the $138$ state points that the five test folds cover between
them (Fig.~\ref{fig:folds}).

\crit{2. Separating $\Gamma$ from $\kappa$} The structure of a 2D Yukawa
liquid depends mostly on the effective coupling~\cite{vaulina2002}
\begin{equation}
    \Gamma^* = \Gamma f(\kappa), \qquad f(\kappa) = \Big(1 + \kappa + \frac{\kappa^2}{2}\Big)e^{-\kappa}.
    \label{eq:gstar}
\end{equation}
Suppose a method reads $\Gamma^*$ perfectly but knows nothing about
$\kappa$, so it always guesses the same $\hat{\kappa}$. Its error in
$\log_{10}\Gamma$ is then a straight line in $\log_{10} f(\kappa)$ with slope $1$,
\begin{equation}
    \log_{10}\hat{\Gamma} - \log_{10}\Gamma
    = \log_{10} f(\kappa) - \log_{10} f(\hat{\kappa}).
    \label{eq:degen}
\end{equation}
A method that
knows $\kappa$ has no such trend (slope $0$). We fit this slope to each
method's test errors. The closer it is to $1$, the more the method confuses
$\Gamma$ with $\kappa$.

\crit{3. Information on $\kappa$ beyond $\Gamma^*$}
Since $\Gamma$ and $\kappa$ are spread unevenly over the grid, knowing
$\Gamma^*$ alone already narrows down $\kappa$. Our second baseline uses
only this. On the training folds it fits $\kappa$ as a smooth function
(a polynomial) of the exact $\log_{10}\Gamma^*$, and applies it to the test
folds. Its mean squared error in $\kappa$ is $\text{MSE}_{\Gamma^*}$, and
\begin{equation}
    F_\kappa = 1 - \frac{\text{MSE}_\kappa}{\text{MSE}_{\Gamma^*}}
    \label{eq:fkappa}
\end{equation}
is the fraction by which a method lowers the mean squared error in
$\kappa$ compared with this baseline. $F_\kappa = 0$ means the snapshot
told the method nothing about $\kappa$ beyond $\Gamma^*$; $F_\kappa = 1$
means it found $\kappa$ exactly.

\crit{4. Speed} We time the full path from raw positions to
prediction per snapshot on one thread of an Apple M4 Pro CPU for every
method.

\section{Results}
\label{sec:results}

\begin{table}[H]
\centering
\caption{Test fold results. Mean $\pm$ std over five folds (RMSE in decades
for $\log_{10}$ targets). Bold is best per column. $\Delta$ (Eq.~\eqref{eq:delta}) compares each CNN
with the best $g(r)$ method picked on validation (QuadRidge for $\Gamma$,
GBTrees for $\Gamma^*$, Ridge for $\kappa$), with its $95\%$ interval.}
\label{tab:main}
\setlength{\tabcolsep}{5pt}
\renewcommand{\arraystretch}{1.45}
\resizebox{\linewidth}{!}{%
\begin{tabular}{l cc cc cc c c c}
\toprule
 & \multicolumn{2}{c}{$\log_{10}\Gamma$}
 & \multicolumn{2}{c}{$\log_{10}\Gamma^*$}
 & \multicolumn{2}{c}{$\kappa$}
 & \multicolumn{1}{c}{Separation}
 & \multicolumn{1}{c}{Beyond $\Gamma^*$}
 & \multicolumn{1}{c}{Speed} \\
\cmidrule(lr){2-3}\cmidrule(lr){4-5}\cmidrule(lr){6-7}\cmidrule(lr){8-8}\cmidrule(lr){9-9}\cmidrule(lr){10-10}
Method & $R^2$ & RMSE & $R^2$ & RMSE & $R^2$ & RMSE & $s$~\eqref{eq:degen} & $F_\kappa$~\eqref{eq:fkappa} & ms \\
\midrule
Peak       & -- & -- & $0.775\sd{0.041}$ & $0.281\sd{0.022}$ & -- & -- & -- & -- & $\mathbf{2.11}$ \\
kNN        & $0.822\sd{0.011}$ & $0.257\sd{0.005}$ & $0.891\sd{0.009}$ & $0.196\sd{0.006}$ & $0.048\sd{0.042}$ & $0.619\sd{0.010}$ & $1.60$ & $-0.05$ & $2.16$ \\
Ridge      & $0.894\sd{0.009}$ & $0.199\sd{0.007}$ & $0.958\sd{0.003}$ & $0.122\sd{0.005}$ & $0.365\sd{0.065}$ & $0.506\sd{0.027}$ & $1.23$ & $0.30$ & $2.12$ \\
QuadRidge  & $0.905\sd{0.010}$ & $0.187\sd{0.005}$ & $\mathbf{0.966}\sd{0.003}$ & $\mathbf{0.110}\sd{0.003}$ & $0.350\sd{0.039}$ & $0.512\sd{0.015}$ & $1.03$ & $0.28$ & $2.12$ \\
GBTrees    & $0.904\sd{0.009}$ & $0.188\sd{0.006}$ & $\mathbf{0.966}\sd{0.003}$ & $\mathbf{0.110}\sd{0.003}$ & $0.275\sd{0.047}$ & $0.541\sd{0.017}$ & $1.23$ & $0.20$ & $2.91$ \\
\addlinespace
CNN, joint & $0.908\sd{0.010}$ & $0.184\sd{0.012}$ & $0.955\sd{0.008}$ & $0.126\sd{0.014}$ & $\mathbf{0.494}\sd{0.047}$ & $\mathbf{0.451}\sd{0.016}$ & $0.81$ & $0.44$ & $4.93$ \\
CNN, $\Gamma$ only & $\mathbf{0.913}\sd{0.010}$ & $\mathbf{0.179}\sd{0.005}$ & -- & -- & -- & -- & $0.93$ & -- & $4.85$ \\
\midrule
Training mean & $-0.003\sd{0.003}$ & $0.611\sd{0.022}$ & $-0.003\sd{0.004}$ & $0.597\sd{0.022}$ & $-0.003\sd{0.002}$ & $0.636\sd{0.008}$ & -- & -- & -- \\
$\kappa$ from true $\Gamma^*$ & -- & -- & -- & -- & $0.095\sd{0.053}$ & $0.604\sd{0.021}$ & -- & $0$ & -- \\
\midrule
$\Delta$~\eqref{eq:delta}, CNN joint
 & \multicolumn{2}{c}{$-0.002\;[-0.013, +0.009]$}
 & \multicolumn{2}{c}{$+0.017\;[+0.009, +0.025]$}
 & \multicolumn{2}{c}{$-0.055\;[-0.078, -0.033]$}
 & & & \\
$\Delta$~\eqref{eq:delta}, CNN $\Gamma$ only
 & \multicolumn{2}{c}{$-0.008\;[-0.017, +0.002]$}
 & \multicolumn{2}{c}{--}
 & \multicolumn{2}{c}{--}
 & & & \\
\bottomrule
\end{tabular}}
\end{table}

\crit{1. Accuracy}
Table~\ref{tab:accuracy} compares, for each target, the CNN with the best
$g(r)$ method picked on validation. The CNN is less accurate for
$\Gamma^*$, tied for $\Gamma$, and clearly more accurate for $\kappa$. The
effective coupling is fully readable from $g(r)$. The $g(r)$ methods reach
$R^2 = 0.966$, and the CNN adds nothing there. For $\kappa$, the CNN
explains about a third more of the variance than the best $g(r)$ method
($R^2 = 0.494$ against $0.365$).

\begin{figure}[htbp]
\centering
\includegraphics[width=\linewidth]{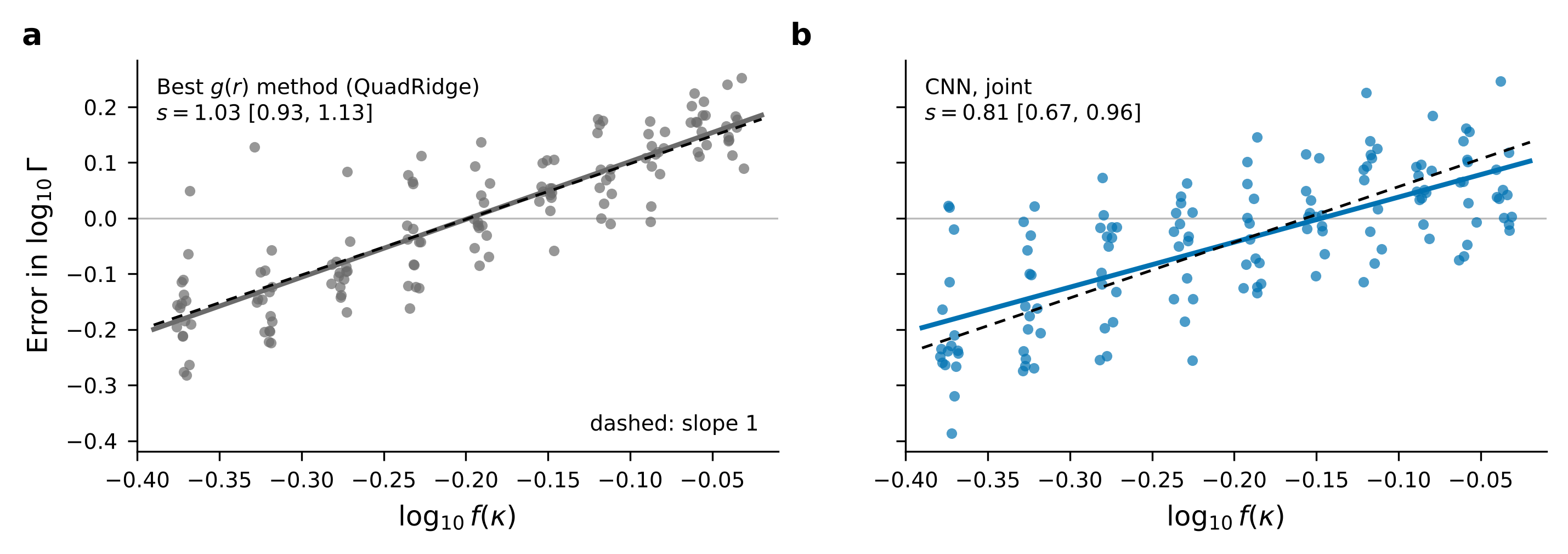}
\caption{Error in $\log_{10}\Gamma$ against $\log_{10} f(\kappa)$, averaged
over the $10$ snapshots of each test state point, for (a)~the best $g(r)$
method and (b)~the joint CNN. Solid lines are fits; the dashed line has
slope $1$, the trend of a method that sees only $\Gamma^*$
(Eq.~\eqref{eq:degen}).}
\label{fig:degeneracy}
\end{figure}

\begin{table}[htbp]
\centering
\caption{CNN against the best $g(r)$ method for each target. $\Delta$ is
the RMSE difference (Eq.~\eqref{eq:delta}) with its $95\%$ interval.}
\label{tab:accuracy}
\renewcommand{\arraystretch}{1.4}
\begin{tabular}{l l c c c c}
\toprule
Target & Best $g(r)$ & $R^2_{g(r)}$ & $R^2_{\text{CNN}}$ & $\Delta$ & Verdict \\
\midrule
$\log_{10}\Gamma^*$ & GBTrees   & $0.966$ & $0.955$ & $+0.017\;[+0.009, +0.025]$ & $g(r)$ better \\
$\log_{10}\Gamma$   & QuadRidge & $0.905$ & $0.913$ & $-0.008\;[-0.017, +0.002]$ & tie \\
$\kappa$            & Ridge     & $0.365$ & $0.494$ & $-0.055\;[-0.078, -0.033]$ & CNN better \\
\bottomrule
\end{tabular}
\end{table}
\crit{2. Separating $\Gamma$ from $\kappa$}
The slope $s$ tells how much of a method's error in $\Gamma$ comes from an error in $\kappa$. $s = 1$ means the method sees only
$\Gamma^*$, $s = 0$ means the method knows $\kappa$. Every $g(r)$
method has $s \geq 1$, and the joint CNN is the only method with $s$ clearly
below $1$ (Fig.~\ref{fig:degeneracy}). Thus all the $g(r)$ methods behave as if they see only $\Gamma^*$, and the joint CNN, with $s = 0.81$ $[0.67, 0.96]$, partly distinguishes $\Gamma$ from $\kappa$. Even the $\Gamma$-only CNN, which is never told about $\kappa$, reaches
$s = 0.93$ $[0.84, 1.02]$, below every $g(r)$ method, since $\Gamma = \Gamma^*/f(\kappa)$ cannot be
found without some estimate of $\kappa$.

\crit{3. Information on $\kappa$ beyond $\Gamma^*$}
The CNN's $\kappa$ predictions have $44\%$ lower mean squared
error ($F_\kappa = 0.44$) than the best guess from the exact $\Gamma^*$, against at most $30\%$
for the $g(r)$ methods (Table~\ref{tab:main}). This suggests a single
snapshot holds information on $\kappa$ that $g(r)$ does not carry.

\crit{4. Speed}
The $g(r)$ methods take $2$--$3$\,ms per snapshot and the CNNs about
$5$\,ms, so the $g(r)$ methods are about twice as fast. All methods are fast
enough to analyse a long experimental recording frame by frame.

\section{Discussion}
\label{sec:discussion}

\begin{figure}[htbp]
\centering
\includegraphics[width=\linewidth]{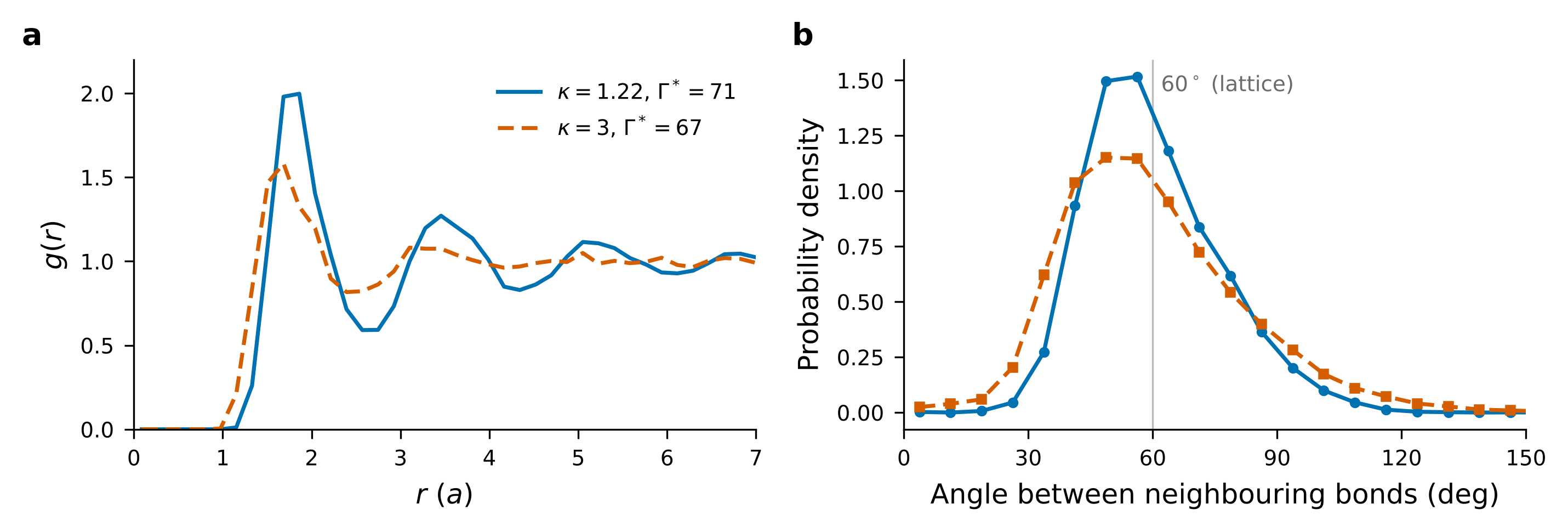}
\caption{Two liquids with nearly equal $\Gamma^*$ ($71$ and $67$) but
different $\kappa$. (a)~$g(r)$ and (b)~distribution of angles between
neighbouring bonds, each averaged over the $10$ snapshots of the state
point.}
\label{fig:kappastructure}
\end{figure}

\textit{What does the CNN see that $g(r)$ misses?}
Two liquids with the same $\Gamma^*$ are expected to look alike. The reason is that $f(\kappa)$ measures how stiff the potential is at the distance
of the nearest neighbours~\cite{vaulina2002}, so equal $\Gamma^*$ means
particles sitting in an equally stiff cage. But this is only
approximate. Figure~\ref{fig:kappastructure} shows two liquids with similar $\Gamma^*$ and different $\kappa$. At larger $\kappa$ the first
peak of $g(r)$ is lower and closer, and the angles between neighbouring
bonds are more spread out. 

The CNN reaches $F_\kappa = 0.44$ against $0.30$ for $g(r)$, so it sees something that $g(r)$ does not. To see what that is, we added extra
structural measures to $g(r)$:
\begin{enumerate}
    \item Bond order $\psi_6$
    \item Distribution of bond angles
    \item Long-wavelength density fluctuations $S(k)$, which were used to separate $\Gamma$ and $\kappa$~\cite{krimans2026}
\end{enumerate}
None of them explains the CNN's better performance (Table~\ref{tab:features}). Each either carries the same information
as $g(r)$, or is too noisy. The
extra information the CNN uses is therefore not in any of these simple
measures, implying that whatever extra the CNN sees comes from a property of local structure that we have not identified yet; this is open to further research.

\begin{table}[H]
\centering
\small
\caption{Information on $\kappa$ beyond $\Gamma^*$ when extra structural
measures are added to $g(r)$.}
\label{tab:features}
\renewcommand{\arraystretch}{1.2}
\begin{tabular}{l c c}
\toprule
Features & Ridge $F_\kappa$ & GBTrees $F_\kappa$ \\
\midrule
$g(r)$                                   & $0.30$ & $0.20$ \\
$g(r)$ + global $\psi_6$                 & $0.30$ & -- \\
$g(r)$ + bond-angle distribution         & $0.26$ & $0.25$ \\
$g(r)$ + distribution of local $\psi_6$  & $0.28$ & $0.20$ \\
$g(r)$ + $S(k)$ at the smallest $k$      & $0.28$ & -- \\
\midrule
CNN                                      & \multicolumn{2}{c}{$0.44$} \\
\bottomrule
\end{tabular}
\end{table}

\textit{Why is the CNN less accurate for $\Gamma^*$?}
The CNN does not predict $\Gamma^*$. We calculate it from the CNN's
$\Gamma$ and $\kappa$, so the two errors add up:
$e_{\Gamma^*} = e_\Gamma + \delta\log_{10} f(\kappa)$. If the errors have
opposite signs they cancel, and $\Gamma^*$ stays accurate. For the $g(r)$
methods they cancel well (correlation $-0.91$), because these methods mix up
$\Gamma$ and $\kappa$ in exactly the way that keeps $\Gamma^*$ right. The
CNN mixes them up less, so its errors cancel less ($-0.84$). This is a
problem of the route, not of the CNN. When GBTrees also calculates $\Gamma^*$
from its own $\Gamma$ and $\kappa$, its error grows from $0.110$ to $0.123$,
close to the CNN's $0.126$. A CNN trained to predict $\Gamma^*$ directly
would be the fair comparison.

\textit{Does image resolution matter?} On fold 0 we repeated the joint CNN
with $256 \times 256$ images ($\Delta = 0.11\,a$, re-tuned blur
$\sigma_b = 1.42$ pixels). The error in $\log_{10}\Gamma^*$ dropped from
$0.147$ to $0.120$, close to the $0.113$ of the best $g(r)$ method on that
fold, and the error in $\log_{10}\Gamma$ from $0.200$ to $0.185$. The error
in $\kappa$ rose from $0.443$ to $0.474$. Finer pixels thus recover most of
the gap in $\Gamma^*$, so part of it comes from pixelation and not only from
the error cancellation above. We keep the $128$-pixel results as the main
ones because this test covers a single fold.

\textit{Does learning $\kappa$ help?} The $\Gamma$-only CNN is slightly
more accurate for $\Gamma$ ($0.179$ against $0.184$), but it separates
$\Gamma$ from $\kappa$ less ($s = 0.93$ against $0.81$). A network trained
only on $\Gamma$ can score well by learning $\Gamma^*$ and a rough guess of
$\kappa$, since that already fixes most of $\Gamma$. A network that must
also predict $\kappa$ is penalised for every wrong $\kappa$, so it has to
learn the features that tell two liquids with the same $\Gamma^*$ apart.
This makes it better at separating the two parameters, at a small cost in
$\Gamma$.

Methods that use trajectories, such as velocity correlations or the motion
of single grains~\cite{liang2023}\cite{liang2025}, can reach $\kappa$ more
directly, but they need many frames at a high frame rate. Our methods need
one frame, which suits experiments that record only still images or where
the plasma drifts during the recording.

\section{Conclusion}
\label{sec:conclusion}

On $1380$ simulated snapshots of $138$ liquid state points, compared under
one five-fold split, the effective coupling appears to be fully contained
in $g(r)$, where the $g(r)$ methods predict $\Gamma^*$ with $R^2 = 0.966$, slightly
more accurately than the CNN. The screening parameter is predicted
significantly better by the CNN ($R^2 = 0.49$ against $0.37$ for the best
$g(r)$ method). Its $\kappa$ predictions have $44\%$ lower mean squared
error than the best guess of $\kappa$ from the exact $\Gamma^*$ alone,
against $30\%$ for $g(r)$, and it is the only method that partly separates
$\Gamma$ from $\kappa$. This suggests that a single snapshot holds some
information on screening beyond $g(r)$, though most of $\kappa$ remains out
of reach. Two limits frame these results. All systems hold $256$ particles, a size set
by the computational cost of $2000$ simulations, and only liquids below
$0.4\,\Gamma_m$ are used, by design, because crystals and liquids near
melting had not equilibrated within the simulated time. Both limits define
the next steps. Larger systems will resolve the long-wavelength fluctuations
that a small box cannot, and crystals with longer equilibration are where
structure responds most strongly to $\kappa$. Graph neural networks acting
directly on particle positions remove the pixelation of the input, and experimental images, with their noise and
finite field of view, are the decisive test. Finding which structural
features carry the extra screening information remains the central open
question.

\section*{Data availability}

The simulation code is archived at
\href{https://doi.org/10.5281/zenodo.25383502}{doi:10.5281/zenodo.25383502}
(\url{https://github.com/KushmanG/Yukawa-Dusty-Plasma-Molecular-Dynamics-Engine}),
the network and $g(r)$ code at
\href{https://doi.org/10.5281/zenodo.25384093}{doi:10.5281/zenodo.25384093}
(\url{https://github.com/KushmanG/YDP-Convolutional-Neural-Network}), and the
dataset at
\href{https://doi.org/10.5281/zenodo.25384501}{doi:10.5281/zenodo.25384501}
(\url{https://github.com/KushmanG/YDP-Datasets}).

\bibliographystyle{unsrt}

\appendix

\section{Earlier data splits}
\label{app:split}

The split of Sec.~\ref{sec:dataset} is the fourth we tried.
\begin{itemize}
    \item \textit{Positional slicing.} The first $70\%$ of the data file went to
          training. The file was sorted by $\Gamma$, so the test held only the largest
          $\Gamma$ and measured extrapolation.
    \item \textit{Split by seed.} Runs of one state point were spread over the sets,
          so every test state point was also seen in training. $\kappa$ reached
          $R^2 = 0.51$ here against $0.31$ with whole state points held out (the code
          also changed between the two).
    \item \textit{Random hold-out.} One random draw of about $15$ state points gave
          no error bar, uneven coverage, and included unequilibrated runs.
\end{itemize}

\section{Hyperparameter search}
\label{app:hpo}

\begin{table}[H]
\centering
\small
\caption{Search ranges and selected values, $40$ trials per network on round
$0$. The two validation losses differ in kind because the joint loss
includes $\kappa$.}
\label{tab:hpo}
\renewcommand{\arraystretch}{1.1}
\begin{tabular}{l l c c}
\toprule
Setting & Range & Joint & $\Gamma$ only \\
\midrule
Learning rate         & $10^{-4}$--$3\times10^{-3}$ (log) & $2.7\times10^{-3}$ & $1.6\times10^{-3}$ \\
Weight decay          & $10^{-6}$--$10^{-2}$ (log)        & $2.1\times10^{-3}$ & $2.4\times10^{-4}$ \\
Batch size            & $16$ or $32$                      & $16$  & $16$ \\
Dropout               & $0$--$0.5$                        & $0.09$ & $0.03$ \\
Kernel size $k$       & $3$ or $5$                        & $5$   & $5$ \\
Base channels $b$     & $16$, $32$ or $48$                & $48$  & $48$ \\
Blur $\sigma_b$ (px)  & $0.5$--$2.0$                      & $0.71$ & $1.04$ \\
Trials completed / pruned & --                            & $10/30$ & $18/22$ \\
Best validation loss  & --                                & $0.0581$ & $0.0138$ \\
\bottomrule
\end{tabular}
\end{table}

Optuna used the TPE sampler (seed $42$) and Hyperband pruning (minimum
$10$ epochs, factor $3$). Each trial ran at most $150$ epochs with early
stopping after $25$, training seed $0$. The tuning cells of round $0$ are
test cells in rounds $1$--$4$, so those rounds may be slightly optimistic.
The chosen $k$ and $b$ sit at the top of their ranges.

\section{Equilibration by distance from melting}
\label{app:equil}

\begin{table}[H]
\centering
\small
\caption{Median relative change between $60\,t_0$ and $120\,t_0$, and the
number of state points that moved towards order (up), grouped by
$\Gamma/\Gamma_m$.}
\label{tab:equil}
\renewcommand{\arraystretch}{1.1}
\begin{tabular}{l c c c c c}
\toprule
$\Gamma/\Gamma_m$ & State points & $g_{\max}$ change & Up & $\psi_6$ change & Up \\
\midrule
$< 0.4$    & $138$ & $+0.02\%$  & $70$ & $+0.21\%$  & $81$ \\
$0.4$--$0.6$ & $10$ & $+0.51\%$ & $5$  & $+1.20\%$  & $9$ \\
$0.6$--$0.7$ & $5$  & $+3.02\%$ & $5$  & $+3.62\%$  & $5$ \\
$0.7$--$0.8$ & $5$  & $+3.82\%$ & $4$  & $+4.62\%$  & $5$ \\
$0.8$--$0.9$ & $3$  & $+2.72\%$ & $3$  & $+3.49\%$  & $3$ \\
$0.9$--$1.0$ & $3$  & $+3.80\%$ & $3$  & $+5.50\%$  & $3$ \\
$1.0$--$1.2$ & $5$  & $+4.31\%$ & $5$  & $+5.31\%$  & $5$ \\
$1.2$--$1.5$ & $5$  & $+3.91\%$ & $5$  & $+6.24\%$  & $5$ \\
$1.5$--$2.5$ & $13$ & $+8.07\%$ & $13$ & $+7.63\%$  & $13$ \\
$> 2.5$    & $13$ & $+10.42\%$ & $13$ & $+10.39\%$ & $13$ \\
\bottomrule
\end{tabular}
\end{table}

A second $20 \times 5$ grid with $20$ runs each agrees. Below
$0.4\,\Gamma_m$ about half ($32$ of $68$) moved up (median $-0.11\%$
in $g_{\max}$, $-0.08\%$ in $\psi_6$), and above $1.5\,\Gamma_m$ all $13$ did.

\bibliography{refs}
\end{document}